\documentclass[runningheads]{llncs}
\usepackage[utf8]{inputenc}
\usepackage[T1]{fontenc}
\usepackage{longtable}

\usepackage{comment}

\usepackage{graphicx}
\usepackage{amssymb}
\usepackage{stmaryrd}
\usepackage{listings}
\lstdefinelanguage{Lean}{
  morekeywords={inductive,where,|},
  sensitive=true,
  morecomment=[l]{--},
  morestring=[b]"
}

\usepackage[most]{tcolorbox}

\tcbset{
  enhanced,
  breakable,
  colback=white,
  colframe=black!55,
  boxrule=0.5pt,
  arc=1mm,
  left=2mm,
  right=2mm,
  top=1.5mm,
  bottom=1.5mm,
}

\newtcolorbox{definitionbox}[1][]{
title=\textbf{Definition},
#1}

\newtcolorbox{theorembox}[1][]{
title=\textbf{Theorem},
#1}

\newtcolorbox{examplebox}[1][]{
title=\textbf{Example},
#1}

\newtcolorbox{proofbox}[1][]{
title=\textbf{Proof},
#1}

\usepackage{booktabs}

\usepackage{xcolor}
\usepackage{listings}

\definecolor{LeanBlue}{RGB}{0,0,255}
\definecolor{LeanGray}{RGB}{100,100,100}

\lstdefinelanguage{Lean}{
  morekeywords={
    inductive,where,def,theorem,abbrev,structure,
    namespace,end,import,open,deriving,
    if,then,else,match,with,
    let,in,forall,exists,exact,by,
    simp,rw,apply,intro,cases,induction,
    constructor,native_decide
  },
  sensitive=true,
  morecomment=[l]{--},
  morecomment=[s]{/-}{-/},
  morestring=[b]"
}

\lstdefinestyle{leanstyle}{
  language=Lean,
  basicstyle=\ttfamily\footnotesize,
  keywordstyle=\color{LeanBlue}\bfseries,
  commentstyle=\color{LeanGray}\itshape,
  columns=fullflexible,
  keepspaces=true,
  showstringspaces=false,
  breaklines=true,
  breakatwhitespace=true,
  tabsize=2,
  frame=single,
  framesep=3pt,
  captionpos=t,
  numbers=none
}

\begin{document}
\title{Formal Semantics and Machine-Checked Metatheory for General Fault Trees in Lean 4}
%
\titlerunning{Semantic Foundations for General Fault Trees in Lean~4}
%
\author{Adnan Rashid\orcidID{0000-0002-9729-584X}}
\authorrunning{A. Rashid et al.}
%
\institute{School of Electrical Engineering and Computer Science (SEECS) \\
National University of Sciences and Technology (NUST) \\
Islamabad, Pakistan \\
\email{adnan.rashid@seecs.nust.edu.pk}}
\maketitle              
%


\begin{abstract}

Fault Tree Analysis (FTA) is widely used to model and analyze failure
propagation in safety-critical systems. While interactive theorem proving has
been applied to formalize fault-tree analyses, comparatively less attention
has been devoted to reusable semantic foundations upon which multiple verified
analyses can be systematically developed.
This paper presents an executable semantic framework for general fault trees
in the Lean~4 interactive theorem prover. The framework defines a unified
abstract syntax supporting AND, OR, NOT, NAND, and NOR gates, together with
Boolean semantics over finite sets of failed basic events. We develop a
machine-checked metatheory covering structural properties, Boolean algebraic
laws, semantic equivalence, and monotonicity. The positive fragment is
characterized within the general language, and we formally prove that every
positive fault tree is semantically monotone.
The effectiveness of the framework is demonstrated through the formalization of a satellite solar-array mechanical deployment. The case study shows
that realistic engineering fault trees can be represented, executed, and
verified using the generic semantic infrastructure without requiring
model-specific semantic definitions or monotonicity proofs.


\end{abstract}



\section{Introduction}
\label{sec:introduction}

Fault Tree Analysis (FTA) is a widely adopted technique for the reliability
and safety assessment of engineering systems. By representing the logical
relationships between component failures and an undesired system-level event, fault trees support the identification of critical failure scenarios and system vulnerabilities. They have consequently been applied across aerospace, nuclear energy, automotive systems, industrial automation, communication networks, medical devices, and other safety-critical domains~\cite{vesely1981fault,iec61025,ericson2015hazard,yazdi2023review}.

As safety-critical systems increase in complexity, stronger assurance is
required from the analyses used to assess their reliability. Conventional
fault-tree tools employ simulation, symbolic manipulation, binary decision
diagrams, and related algorithmic techniques for qualitative and quantitative analysis. Although effective in practice, confidence in their implementations is typically established through algorithm design, testing, and empirical validation rather than machine-checked mathematical proofs. Formal methods provide a complementary approach in which models, analyses, and correctness properties can be specified and verified within a mathematically rigorous framework~\cite{khlaif2022formal,krichen2023formal}.

Interactive theorem proving is particularly suitable for this purpose because formal models and their properties can be accompanied by proofs checked by a trusted kernel. Theorem provers have been applied to reliability block diagrams, fault trees and event trees, demonstrating the feasibility of machine-checked reliability analysis~\cite{ahmed2016deep,abdelghany2021eventtree,elderhalli2019methodology,elderhalli2019rewriting}. Existing developments, however, have primarily focused on particular reliability-analysis theories or verification procedures. A complementary challenge is to establish reusable semantic foundations that assign precise meaning to fault-tree constructs and provide a common basis for executable analysis, semantic reasoning, transformations, and subsequent correctness proofs~\cite{winskel1993formal,plotkin2004structural}.

This challenge is particularly relevant for \emph{general} fault trees. In the language considered here, the positive fragment contains the monotone AND and OR operators and corresponds to coherent fault trees when the structural well-formedness requirements are satisfied. The general language additionally supports NOT, NAND, and NOR. This distinction is semantically important, increasing the set of failed basic events cannot prevent the top event of a positive fault tree, whereas this monotonicity property does not hold in general in the presence of negation. A reusable framework should therefore support the richer language while formally identifying the fragment for which monotonicity is guaranteed.

We develop such a framework in Lean~4~\cite{moura2021lean4}. The complete Lean~4 formalization is publicly available online\footnote{\url{https://github.com/codeforpapers3/gftlean4}}. Lean~4 combines dependent type theory with functional programming, allowing executable definitions and machine-checked proofs to coexist within the same development. Its inductive datatypes and recursive functions naturally capture fault-tree structure and evaluation, while semantic properties can be proved about the same executable definitions. The resulting proof terms are checked by Lean's kernel, providing a small trusted foundation for the verified results. These features make Lean~4 particularly suitable for developing an executable semantic theory without maintaining separate artifacts for modeling, computation, and verification.

Using these capabilities, we define a unified language for general fault trees and an executable Boolean semantics over finite sets of failed basic events. We develop structural and Boolean properties, semantic equivalence, and a predicate-based characterization of the positive fragment, culminating in a generic proof that every positive fault tree is monotone. The emphasis is on a reusable semantic infrastructure rather than the verification of a particular fault-tree analysis algorithm. We demonstrate the applicability of the framework by formalizing a satellite solar-array deployment, including a hinge subsystem and the complete mechanical deployment fault tree.

The primary contributions are:

\begin{itemize}

\item A unified Lean~4 language and executable Boolean semantics for general fault trees supporting AND, OR, NOT, NAND, and NOR gates.

\item A reusable machine-checked metatheory covering structural properties,
Boolean algebraic laws, and semantic equivalence.

\item A predicate-based characterization of the positive fragment and a
generic proof that every positive fault tree is semantically monotone.

\item Formalization and verification of a satellite solar-array
deployment using the generic semantic infrastructure.

\end{itemize}

The remainder of the paper is organized as follows.
Section~\ref{sec:background} reviews fault trees and Lean~4.
Section~\ref{sec:syntax} introduces the formal language, and
Section~\ref{sec:semantics} presents its executable semantics. We develop the machine-checked metatheory in Section~\ref{sec:metatheory}. Section~\ref{sec:casestudy} presents the satellite solar-array case study, and Section~\ref{sec:related} discusses related work. Finally,
Section~\ref{sec:conclusion} concludes the paper.


\vspace*{-0.2cm}

\section{Background} \label{sec:background}

This section reviews the fault-tree concepts required throughout the paper and briefly introduces the Lean~4 features underlying the formalization.

\vspace*{-0.2cm}

\subsection{General Fault Trees}

FTA represents system failures using a hierarchical model whose root denotes an undesired system-level event, called the \emph{top event}, and whose leaves represent basic component failures or external events. Internal nodes are logical gates that specify how lower-level failures combine to produce higher-level events~\cite{vesely1981fault,iec61025}. A set of basic events whose simultaneous occurrence causes the top event is called a \emph{cut set}. Cut sets provide a qualitative characterization of the combinations of component failures sufficient to produce system failure.
A cut set is \emph{minimal} if none of its proper subsets is itself a cut set.

Fault trees are commonly distinguished as \emph{coherent} or \emph{general}. Coherent fault trees are constructed from monotone operators, typically AND and OR, so additional basic-event failures cannot prevent an already occurring top event. General fault trees may additionally contain non-monotone operators such as NOT, NAND, and NOR, allowing negative or inhibitory conditions to be represented. In the presence of such operators, monotonicity no longer holds in general. For example, the negation of a basic event may become false when that event occurs.

In our formalization, general fault trees constitute the underlying language, while the positive fragment is identified within this language by the predicate \texttt{Positive}. This fragment corresponds to coherent fault trees when the structural well-formedness requirements are also satisfied. The predicate accepts basic events and recursively permits only AND and OR gates, excluding NOT, NAND, and NOR. The positive fragment therefore does not require a separate syntax or semantics. Positivity and monotonicity are also kept conceptually distinct, \texttt{Positive} characterizes the permitted operators, while Section~\ref{sec:metatheory} formally establishes that every positive fault tree is semantically monotone.


\subsection{Lean~4}

Lean~4 is an interactive theorem prover and functional programming language
based on dependent type theory~\cite{moura2021lean4}. Following the
propositions-as-types principle, propositions are represented as types and
proofs as terms that are ultimately checked by Lean's trusted kernel.

Inductive datatypes and recursive functions are particularly relevant to our development, as they provide natural representations of recursively structured fault trees and executable definitions of their structural operations and Boolean semantics. Properties of these definitions can then be stated and proved within the same environment, including through structural induction. The framework also uses finite sets to represent failed-event configurations, allowing concrete fault-tree models to be evaluated directly in Lean~4 while the same formal definitions serve as the basis for the machine-checked semantic results developed later in the paper.


\vspace*{-0.2cm}

\section{Formal Language of General Fault Trees}
\label{sec:syntax}

A reusable semantic framework first requires a precise language for representing
fault trees. Rather than embedding fault trees directly into Boolean
expressions or introducing separate syntactic categories for different classes
of models, we define a single inductive language supporting both monotone and
non-monotone operators. Semantic definitions and metatheoretical results can
therefore be developed over a common representation, while specialized classes
of fault trees are identified through logical predicates.


\vspace*{-0.2cm}

\subsection{Abstract Syntax}

A general fault tree consists of \emph{basic events}, representing elementary
component failures, and \emph{gate nodes}, representing logical combinations
of child fault trees. The language considered here supports AND, OR, NOT, NAND,
and NOR gates. Its abstract syntax is represented in Lean~4 by the inductive
datatypes shown in Listing~\ref{lst:syntax}.

\begin{lstlisting}[
style=leanstyle,
caption={Abstract syntax of general fault trees.},
label={lst:syntax}]
inductive GGate where
  | andGate | orGate
  | notGate | nandGate | norGate

inductive GFTree (Event : Type) where
  | basic : Event -> GFTree Event
  | gate  : GGate ->
            List (GFTree Event) ->
            GFTree Event
\end{lstlisting}

The type parameter \texttt{Event} keeps basic events abstract, allowing the
same language to be instantiated for different application domains. A gate
stores its type together with a list of child trees, supporting variable
fan-in without separate constructors for different numbers of inputs. The
recursive structure of \texttt{GFTree} also provides a natural basis for the
recursive semantics and structural proofs developed later.

For convenient model construction, the framework provides the smart
constructors \texttt{BE}, \texttt{AND}, \texttt{OR}, \texttt{NOT},
\texttt{NAND}, and \texttt{NOR}, together with auxiliary operations for
inspecting tree structure. In particular, \texttt{NOT} constructs a unary
node, while the underlying datatype remains sufficiently general to represent
raw syntax before structural validity is imposed.


\vspace*{-0.2cm}

\subsection{Well-Formedness}

The datatype \texttt{GFTree} deliberately separates syntax from structural validity. The raw representation can therefore contain gate applications whose
arities are inappropriate for fault-tree modeling. These constraints are captured independently by the \texttt{WellFormed} predicate.

Basic events are well formed directly. AND, OR, NAND, and NOR gates must have at least one child, whereas NOT must have exactly one; in every case, the child
subtrees must themselves be well formed. This separation keeps the underlying datatype compact, makes structural assumptions explicit in theorems that require them, and allows the executable semantics to remain total over the raw syntax.


\subsection{Positive Fragment}

The positive fragment consists of fault trees constructed only from basic
events and the monotone AND and OR operators. For well-formed trees, this
fragment corresponds to the coherent fault trees described in
Section~\ref{sec:background}. Rather than introducing a second abstract syntax,
the framework identifies this fragment directly within \texttt{GFTree} using
the predicate \texttt{Positive}, shown in Listing~\ref{lst:positive}.

\begin{lstlisting}[
style=leanstyle,
caption={Characterization of the positive fragment.},
label={lst:positive}]
def Positive : GFTree Event -> Prop
  | .basic _ => True
  | .gate .andGate ts =>
      forall t in ts, Positive t
  | .gate .orGate ts =>
      forall t in ts, Positive t
  | .gate .notGate _  => False
  | .gate .nandGate _ => False
  | .gate .norGate _  => False
\end{lstlisting}

Basic events are positive, while AND and OR preserve positivity when all their
child subtrees are positive. Trees containing NOT, NAND, or NOR are excluded.
Positivity is deliberately kept separate from well-formedness:
\texttt{Positive} restricts the operators that may occur, whereas
\texttt{WellFormed} enforces the required gate arities. A structurally valid
positive model therefore satisfies both predicates.

For convenient construction of certified positive models, the framework also
defines the proof-carrying structure

\vspace*{-0.2cm}

\[
\texttt{PositiveTree Event}
=
\{\,t : \texttt{GFTree Event} \mid \texttt{Positive}\;t\,\}.
\]


A \texttt{PositiveTree} packages a general fault tree together with a proof of its positivity, while constructors such as \texttt{PBE}, \texttt{PAND}, and \texttt{POR} preserve this property by construction. This structure does not introduce a second fault-tree language, the underlying model remains a \texttt{GFTree} and is interpreted by the same executable semantics as the general language.

This organization keeps syntactic restriction separate from semantic behavior. The predicate \texttt{Positive} identifies the fragment containing only basic events, AND, and OR, whereas monotonicity is a property of its evaluation. Section~\ref{sec:metatheory} formally connects these notions by proving that every positive fault tree is semantically monotone.


\section{Executable Semantics} \label{sec:semantics}

The abstract syntax introduced in Section~\ref{sec:syntax} specifies the structure of general fault trees but not their meaning. We therefore define an executable Boolean semantics that interprets a fault tree under a finite set of failed basic events. The semantics is independent of any particular analysis
algorithm and provides the common interpretation used throughout the subsequent metatheory.


\subsection{Semantic Interpretation}

Let $C$ denote a finite set of failed basic events. A basic event evaluates to \texttt{true} exactly when it belongs to $C$. Gate nodes are interpreted recursively, i.e., AND requires all children to evaluate to \texttt{true}, OR requires at least one, NOT negates its child, and NAND and NOR negate the corresponding AND and OR evaluations.

The semantics is implemented in Lean~4 by the mutually recursive functions \texttt{eval}, \texttt{evalAll}, and \texttt{evalAny}. Listing~\ref{lst:eval} shows the principal evaluation function.

\begin{lstlisting}[
style=leanstyle,
mathescape=true,
caption={Executable semantics of general fault trees.},
label={lst:eval}]
def eval [DecidableEq Event]
    (C : CutSet Event) : GFTree Event -> Bool
  | .basic e => decide (e $\in$ C)
  | .gate .andGate ts => evalAll C ts
  | .gate .orGate ts  => evalAny C ts
  | .gate .notGate ts =>
      match ts with
      | [t] => !(eval C t)
      | _   => false
  | .gate .nandGate ts => !(evalAll C ts)
  | .gate .norGate ts  => !(evalAny C ts)
\end{lstlisting}

The auxiliary functions \texttt{evalAll} and \texttt{evalAny} recursively evaluate conjunction and disjunction over lists of child trees. Failed-event
configurations are represented in the Lean~4 development by the type \texttt{CutSet Event}, implemented as a finite set over the event type.
Despite this implementation name, an argument supplied to \texttt{eval} is
simply a configuration of failed basic events and need not satisfy the fault
tree. We therefore use the terms \emph{failed-event set} and
\emph{event configuration} for such inputs, whether a configuration is a cut
set of a particular tree is determined separately by the semantic
satisfaction relation introduced in Section~\ref{sec:satisfaction}.


For a tree $t$ and configuration $C$, we write

\vspace*{-0.2cm}

\[
\llbracket t \rrbracket_C = \texttt{eval}\;C\;t.
\]

For well-formed fault trees, the semantics is characterized by

\vspace*{-0.2cm}

\[
\begin{aligned}
\llbracket e \rrbracket_C
  &= (e \in C),\\
\llbracket \operatorname{AND}(t_1,\ldots,t_n) \rrbracket_C
  &= \bigwedge_{i=1}^{n}\llbracket t_i\rrbracket_C,\\
\llbracket \operatorname{OR}(t_1,\ldots,t_n) \rrbracket_C
  &= \bigvee_{i=1}^{n}\llbracket t_i\rrbracket_C,\\
\llbracket \operatorname{NOT}(t) \rrbracket_C
  &= \neg\llbracket t\rrbracket_C,\\
\llbracket \operatorname{NAND}(t_1,\ldots,t_n) \rrbracket_C
  &= \neg\bigwedge_{i=1}^{n}\llbracket t_i\rrbracket_C,\\
\llbracket \operatorname{NOR}(t_1,\ldots,t_n) \rrbracket_C
  &= \neg\bigvee_{i=1}^{n}\llbracket t_i\rrbracket_C.
\end{aligned}
\]

\vspace*{-0.1cm}

The Lean definition remains total over the raw syntax. A NOT node whose arity
is not one evaluates to \texttt{false}; such nodes are excluded from valid
fault-tree models by the \texttt{WellFormed} predicate introduced in
Section~\ref{sec:syntax}. For well-formed models, the executable definition
therefore realizes the Boolean interpretation above.


\vspace*{-0.4cm}

\subsection{Executable Evaluation}

Since \texttt{eval} is executable, concrete fault-tree models can be evaluated
directly within Lean~4 under arbitrary failed-event configurations. The same
definition serves both as an executable evaluator and as the semantic basis
for the machine-checked theorems, avoiding the need for a separate
implementation. Concrete evaluations can therefore be used to inspect model
behavior, while general properties are established over the same semantic
function. Section~\ref{sec:casestudy} illustrates both uses on the satellite
solar-array models.


\vspace*{-0.2cm}

\subsection{Semantic Satisfaction}
\label{sec:satisfaction}

Building on \texttt{eval}, the framework defines when a failed-event configuration causes the top event of a fault tree. For a configuration $C$ and tree $t$,

\vspace*{-0.1cm}

\[
\texttt{IsCutSet}(C,t)
\quad\stackrel{\mathrm{def}}{\Longleftrightarrow}\quad
\texttt{eval}\;C\;t = \texttt{true}.
\]

The predicate \texttt{IsCutSet} is therefore a semantic specification rather than a cut-set generation algorithm. It characterizes the configurations that
satisfy a fault tree according to its executable semantics and provides a correctness criterion for future cut-set generation procedures. Such a procedure can be verified by showing that every generated event set satisfies \texttt{IsCutSet}.

This distinction separates the meaning of a fault tree from the algorithms that operate on it. The semantic layer specifies when the top event occurs, while analysis procedures can subsequently be developed and proved correct with respect to the same definition. The next section develops the machine-checked properties of this semantic foundation.


\section{Machine-Checked Metatheory}
\label{sec:metatheory}

The executable semantics of Section~\ref{sec:semantics} provides a precise meaning for general fault trees, but a reusable verification framework also requires reasoning principles that are independent of a particular model or analysis algorithm. We therefore develop a machine-checked metatheory covering structural reasoning, semantic equivalence, Boolean algebra, and monotonicity. These results build upon one another, i.e., structural properties support recursive
proofs, semantic equivalence provides a behavioral notion of equality, Boolean laws are expressed using this equivalence, and compositional monotonicity
results lead to a generic theorem for the positive fragment. Table~\ref{tab:metatheory} summarizes the main verified results.

\vspace*{-0.3cm}

\begin{table}[!ht]
\centering
\caption{Summary of the machine-checked metatheory.}
\label{tab:metatheory}
\renewcommand{\arraystretch}{1.08}
\small
\begin{tabular}{p{3.2cm}p{8.8cm}}
\toprule
\textbf{Category} & \textbf{Representative Verified Results} \\
\midrule
Structural &
Size and height properties; event and gate measures;
subtree and occurrence reasoning \\

Semantic equivalence &
Reflexivity, symmetry, transitivity; preservation of satisfaction
and monotonicity \\

Boolean algebra &
Double negation; AND/OR negation identities;
commutativity, associativity, idempotence, and absorption \\

Monotonicity &
Basic-event and compositional AND/OR monotonicity;
positive-fragment theorem; non-monotone NOT/NAND/NOR examples \\
\bottomrule
\end{tabular}
\end{table}


\vspace*{-0.8cm}

\subsection{Structural Properties}

The structural theory defines executable measures including tree size, height,
basic-event count, gate count, and degree, together with explicit subtree and
event-occurrence relations. Machine-checked lemmas establish fundamental
properties of these definitions and provide supporting results for recursive
reasoning over \texttt{GFTree}. In particular, the formalization proves that
each immediate child is strictly smaller than its enclosing gate, a property
used to justify termination of recursive proofs such as the generic
monotonicity result developed below. The structural layer therefore supports
both the inspection of concrete models and recursive reasoning in the semantic
theory.


\vspace*{-0.2cm}

\subsection{Semantic Equivalence}

Two fault trees are semantically equivalent when they evaluate identically
under every finite failed-event configuration. We write

\[
t_1 \simeq t_2
\quad\stackrel{\mathrm{def}}{\Longleftrightarrow}\quad
\forall C,\;
\texttt{eval}\;C\;t_1 =
\texttt{eval}\;C\;t_2.
\]

This notion is formalized in Lean~4 by the predicate \texttt{SemEquiv}, where \texttt{SemEquiv t1 t2} states that \texttt{t1} and \texttt{t2} evaluate to the same Boolean value under every failed-event configuration. The relation is proved to be reflexive, symmetric, and transitive. Equivalence also preserves properties defined through the executable semantics. In particular, equivalent trees satisfy exactly the same failed-event configurations, as captured by the following theorem:


\begin{lstlisting}[
style=leanstyle,
caption={Semantic satisfaction preserved by equivalence.},
label={lst:semequiv}]
theorem SemEquiv.isCutSet_iff
    (h : SemEquiv t1 t2)
    (C : CutSet Event) :
    IsCutSet C t1 <-> IsCutSet C t2
\end{lstlisting}

The development further proves that semantic equivalence preserves
monotonicity. Consequently, replacing a fault tree by a semantically equivalent
one cannot change either its satisfying configurations or its monotonicity
behavior. The proof-carrying \texttt{PositiveTree} interface introduced in
Section~\ref{sec:syntax} is also shown to preserve the evaluation of its
underlying general fault tree, so no separate semantics is required for the
positive fragment.


\subsection{Boolean Algebra}

The executable semantics satisfies the expected Boolean laws. We formalize
double negation, AND and OR negation identities, idempotence, commutativity,
associativity, and absorption. These properties are stated primarily using
\texttt{SemEquiv}, so they establish equality of behavior under every
failed-event configuration rather than syntactic equality of fault-tree
expressions. The following theorem, for example, characterizes NAND as the
negation of an AND gate:

\begin{lstlisting}[
style=leanstyle,
caption={Machine-checked NAND negation identity.},
label={lst:demorgan}]
theorem Negation_AND
    (ts : List (GFTree Event)) :
    SemEquiv
      (NOT (AND ts))
      (NAND ts)
\end{lstlisting}

Because the theorem is stated for a list of child trees, it applies directly
to arbitrary fan-in AND gates. The remaining Boolean laws are established in
the same semantic style and provide reusable reasoning principles for
semantics-preserving transformations and future verified simplification
procedures.


\subsection{Monotonicity}

The principal metatheoretical result connects the syntactic positive fragment
with semantic monotonicity. A fault tree is monotone when extending a
failed-event configuration cannot make an already occurring top event become
false. Formally,

\vspace*{-0.4cm}

\[
\texttt{Monotone}(t)
\quad\stackrel{\mathrm{def}}{\Longleftrightarrow}\quad
\forall C,D,\;
C \subseteq D
\land
\texttt{IsCutSet}(C,t)
\Longrightarrow
\texttt{IsCutSet}(D,t).
\]

\vspace*{-0.1cm}

This property does not hold for arbitrary general fault trees. The Lean development includes explicit machine-checked counterexamples for simple NOT, NAND, and NOR trees, showing that the restriction imposed by \texttt{Positive} has genuine semantic significance. For the positive fragment, monotonicity is established compositionally, i.e., basic events are monotone, while AND and OR preserve monotonicity whenever their child trees are monotone.

These compositional results culminate in the generic theorem:

\begin{lstlisting}[
style=leanstyle,
caption={Generic monotonicity theorem.},
label={lst:monotonicity}]
theorem positive_monotone
    [DecidableEq Event] :
    forall t : GFTree Event,
      Positive t -> Monotone t
\end{lstlisting}

The proof follows the recursive structure of the fault tree. The basic-event case follows from inclusion of failed-event sets, while the AND and OR cases use the monotonicity of their child subtrees together with the corresponding compositional lemmas. The NOT, NAND, and NOR cases are eliminated by the positivity assumption. Once positivity has been established for a concrete
model, its monotonicity therefore follows from this language-level theorem rather than requiring a separate model-specific proof. The satellite solar-array models in Section~\ref{sec:casestudy} illustrate this reuse.


\section{Satellite Solar-Array Case Study}
\label{sec:casestudy}

To demonstrate the applicability of the proposed framework, we formalize the satellite solar-array deployment presented in~\cite{SolarArray2011}. The paper models failures in the mechanical deployment mechanism of a spacecraft solar array and provides a realistic
engineering setting in which to exercise the syntax, executable semantics, and machine-checked metatheory developed in the preceding sections.
It contains fault-tree models at different levels of the
deployment mechanism. We formalize both the hinge subsystem and the complete mechanical deployment system. These models serve complementary purposes. The hinge fault tree contains both AND and OR gates and therefore exercises nontrivial combinations of positive operators, whereas the complete mechanical-system model provides a substantially larger hierarchical instantiation of the framework. However, here, we only present the formalization of mechanical deployment system.


\subsection{Mechanical Deployment System}

\begin{figure}[!ht]
\centering
\includegraphics[width=.94\linewidth]{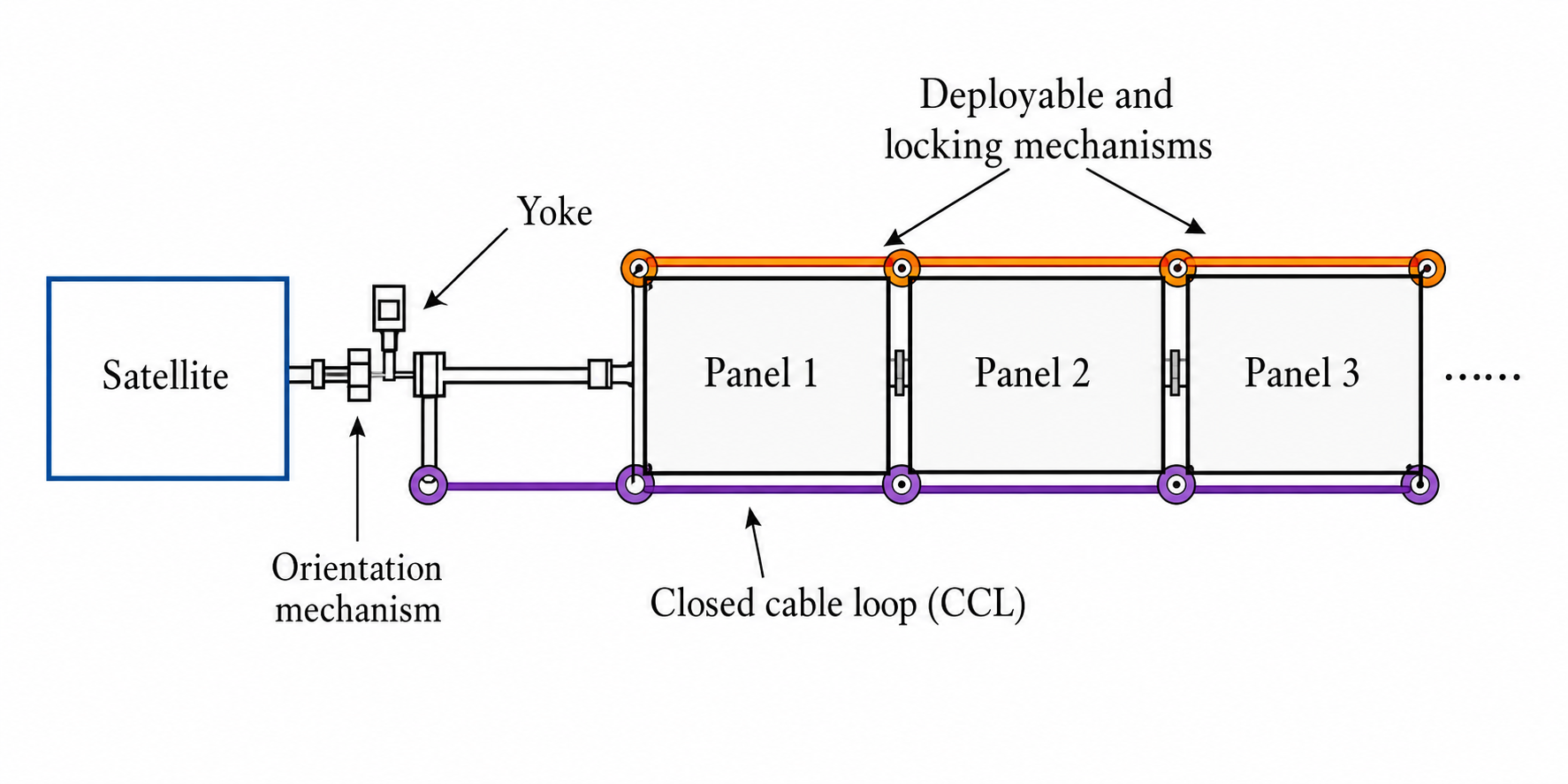}
\vspace*{-1.0cm}
\caption{Satellite solar-array deployment mechanism~\cite{SolarArray2011}.}
\label{fig:solar_system}
\end{figure}

Figure~\ref{fig:solar_system} illustrates the satellite solar-array deployment mechanism provided in~\cite{SolarArray2011}. The system contains several mechanical components involved in deployment, including hinges, solar panels, the closed cable loop (CCL), and associated orienting and locking mechanisms.
Failures of these components may prevent successful deployment of the solar
array.

\vspace*{-0.75cm}

\vspace*{-0.4cm}

\begin{figure*}[!ht]
\includegraphics[width=1.06\textwidth]{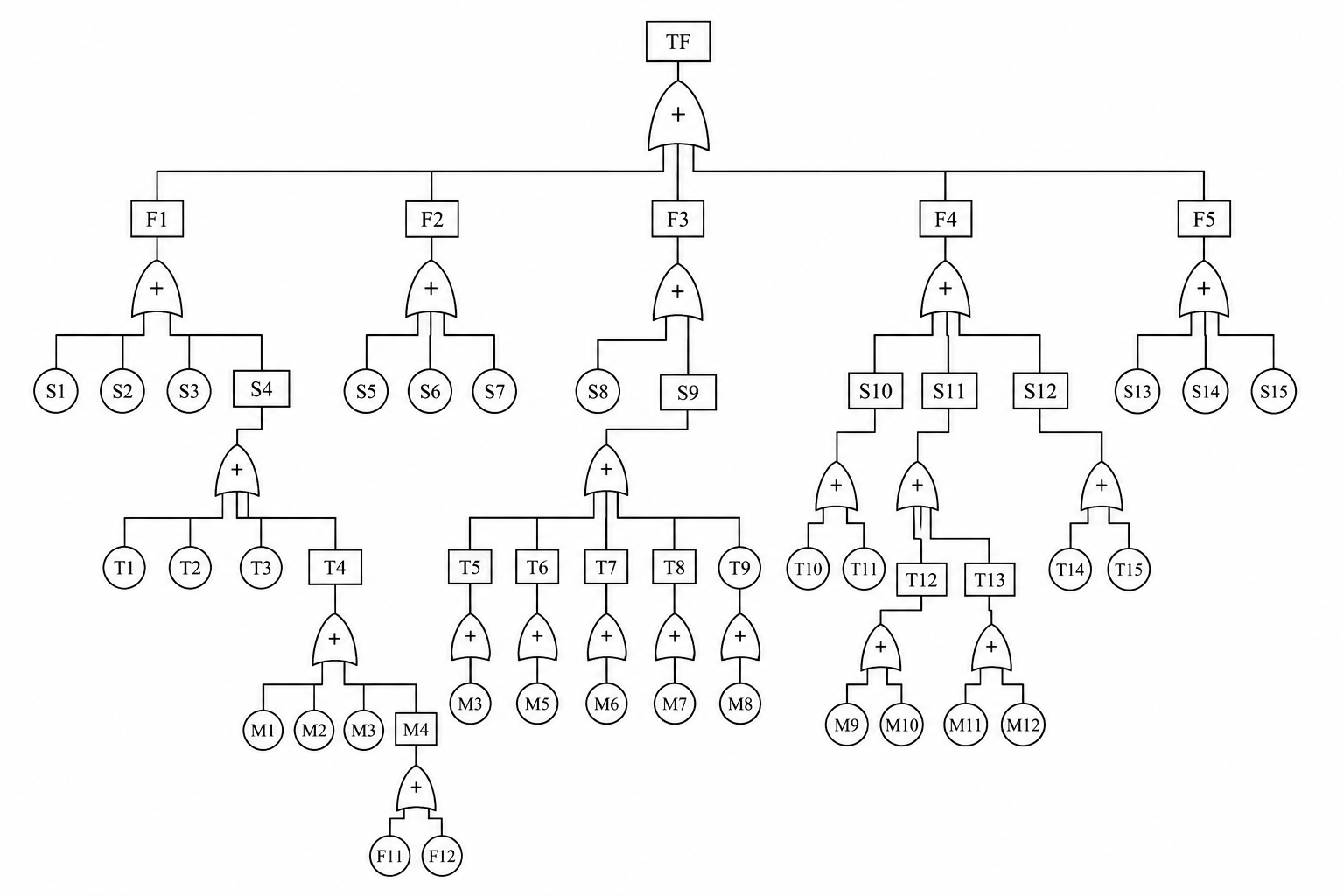}
\caption{Fault tree of the satellite solar-array mechanical deployment
system. The event markers used in~\cite{SolarArray2011}
are mapped to their corresponding basic failure events in
Table~\ref{tab:solar-events} of Appendix~\ref{app:solar-mapping}.}
\label{fig:solar_ft}
\end{figure*}

The corresponding mechanical-system fault tree is shown in Figure~\ref{fig:solar_ft}. The figure retains the event markers used in~\cite{SolarArray2011}, including the hierarchical labels \(F_i\), \(S_i\),
\(T_i\), \(M_i\), \(FI_i\), and the basic-event identifiers \(G_i\).
For clarity and traceability to the original model, the correspondence between
these markers and their associated failure events is provided in
Table~\ref{tab:solar-events} of Appendix~\ref{app:solar-mapping}. The same
marker structure is followed when reconstructing the fault tree in Lean~4.

A minor inconsistency concerns marker \(T_8\).
The event table in~\cite{SolarArray2011} associates \(T_8\) with \(G_{15}\)
(high friction coefficient), whereas the corresponding fault-tree diagram also
places \(M_7\) and \(M_8\) beneath this marker. To preserve the information
provided by both representations, the Lean~4 model encodes \(T_8\) as an OR
node containing \(G_{15}\) together with the branches represented by \(M_7\)
and \(M_8\).

The resulting formal model contains 33 distinct basic events. Its intermediate
structure is represented using the gate constructors introduced in
Section~\ref{sec:syntax}. Since the reconstructed mechanical-system model uses
only OR gates, it belongs to the positive fragment of the general language.


\subsection{Formalization and Executable Evaluation}

The solar-array deployment system is represented directly using the \texttt{GFTree} syntax. Basic failures are encoded using \texttt{BE}, while intermediate events are constructed from the AND and OR constructors provided by the framework. The complete mechanical-system model is represented as {\small{\texttt{SolarArrayFailure : GFTree}}} {\small{\texttt{ SolarEvent}}}. The complete Lean~4 development, including the generic fault-tree framework and the satellite
solar-array case study, is publicly available in the accompanying artifact
repository\footnote{\url{https://github.com/codeforpapers3/gftlean4}}.

No case-study-specific semantics is introduced. Both the hinge subsystem and
the complete mechanical-system model are interpreted by the same \texttt{eval}
function defined for the general language in Section~\ref{sec:semantics}.
Consequently, the formal models can be executed directly under different
failed-event configurations while remaining subject to the same semantic
theory developed for arbitrary \texttt{GFTree} models.
For the complete mechanical-system model, the executable semantics verifies,
for example,

\vspace*{-0.1cm}

\[
\begin{aligned}
\texttt{eval}\;\{\texttt{G1}\}\;
  \texttt{SolarArrayFailure} &= \texttt{true},\\
\texttt{eval}\;\{\texttt{G32}\}\;
  \texttt{SolarArrayFailure} &= \texttt{true},\\
\texttt{eval}\;\emptyset\;
  \texttt{SolarArrayFailure} &= \texttt{false}.
\end{aligned}
\]


These evaluations show that representative component failures propagate to
the top event according to the encoded model, whereas the absence of basic
failures does not trigger system failure. They are established directly in
Lean~4 using the executable definition of \texttt{eval}, rather than through
a separate implementation written for the case study.

The hinge subsystem exercises a richer combination of positive operators. In particular, the formal development verifies that simultaneous failure of the main and backup driving springs triggers the corresponding AND-based branch, whereas failure of the main spring alone does not. Additional executable checks cover combinations involving material characteristics, temperature, friction, and locking failures. The two models therefore exercise the same semantics on fault trees with different structures and levels of complexity.


\subsection{Machine-Checked Verification}

The principal purpose of the case study is to demonstrate how the generic
metatheory can be reused for concrete engineering fault trees. For the complete
mechanical-system model of the solar array, the Lean~4 development proves that the reconstructed
fault tree is structurally well formed and belongs to the positive fragment.
Its semantic monotonicity is then obtained as a consequence of the generic
metatheory rather than through a separate induction over the solar-array
model.

In particular, after establishing positivity of
\texttt{SolarArrayFailure}, the generic theorem
\texttt{positive\_monotone} from Section~\ref{sec:metatheory} is instantiated
directly:

\begin{lstlisting}[
style=leanstyle,
caption={Deriving monotonicity of the solar-array model from the generic
theorem.},
label={lst:solar-monotone}]
theorem SolarArrayFailure_monotone :
    Monotone SolarArrayFailure := by
  exact positive_monotone
    SolarArrayFailure
    SolarArrayFailure_positive
\end{lstlisting}

\vspace*{0.2cm}

The hinge subsystem follows the same verification pattern. Its structural
well-formedness and positivity are first established in Lean~4, after which
monotonicity follows by applying the same generic theorem. Hence, neither
case-study model requires an independent model-specific proof of monotonicity
once membership in the positive fragment has been established.

The formalization additionally constructs proof-carrying
\texttt{PositiveTree} views of both models. These package the underlying \texttt{GFTree} together with its positivity evidence and consequently inherit monotonicity from the corresponding generic result for certified positive trees. The case study therefore separates model-specific obligations, such as structural validity and positivity, from semantic properties that can be inherited from the reusable language-level metatheory.


\subsection{Discussion}

Table~\ref{tab:casestudy} compares the structural characteristics and verification results of the hinge and complete mechanical-system models for the solar array. All structural measures are computed directly from their Lean~4 representations using the generic functions introduced earlier. The hinge model contains eight distinct basic events appearing across $14$ leaf occurrences, whereas the complete mechanical-system model contains $33$ distinct basic events and $18$ gate
nodes, giving a total tree size of $51$. Both models have height six despite their different sizes and gate structures.

\begin{table}[!ht]
\centering
\caption{Summary of the satellite solar-array formalization.}
\label{tab:casestudy}
\renewcommand{\arraystretch}{1.10}
\small
\begin{tabular}{p{5.0cm}p{2.5cm}p{3.5cm}}
\toprule
\textbf{Characteristic} &
\textbf{Hinge} &
\textbf{Mechanical System} \\
\midrule
Distinct basic events & 8 & 33 \\
Gate types & AND, OR & OR \\
Tree size & 26 & 51 \\
Tree height & 6 & 6 \\
Gate count & 12 & 18 \\
Leaf count & 14 & 33 \\
Root degree & 2 & 5 \\
Well-formed & \checkmark & \checkmark \\
Positive & \checkmark & \checkmark \\
Monotone & \checkmark & \checkmark \\
\bottomrule
\end{tabular}
\end{table}

The comparison highlights the reuse of the framework across models with
different structures. The hinge model exercises both AND and OR semantics,
while the larger mechanical-system model demonstrates that the same language,
evaluator, and theorem library can be instantiated for a more substantial
hierarchical fault tree. In each case, model-specific reasoning is limited to
properties such as structural validity and positivity, while semantic
consequences such as monotonicity are obtained from the reusable metatheory.


\section{Related Work}
\label{sec:related}

Interactive theorem proving has been used extensively for formal dependability
analysis, particularly in HOL4. Early fault-tree developments introduced
higher-order-logic formalizations of static fault trees and later provided a
deep embedding in which fault trees are represented as structured formal
objects suitable for recursive reasoning
~\cite{ahmed2016deep}. Related HOL4 libraries have also
been developed for reliability block diagrams and event trees~\cite{ahmed2016rbd,abdelghany2021eventtree}, establishing
a broad foundation for machine-checked reliability and safety analysis.

This line of research was subsequently extended to Dynamic Fault Trees (DFTs).
Elderhalli \emph{et al.} developed HOL4 support for qualitative and
probabilistic DFT analysis, including dynamic gates, cut sets, cut sequences,
and probability-of-failure reasoning
~\cite{elderhalli2019methodology,elderhalli2020framework}. They also formally
verified DFT rewriting rules, including rules for n-ary AND, OR, PAND, and
voting gates~\cite{elderhalli2019rewriting}. More recent work combines DFT and
dynamic reliability block diagram theories and establishes equivalence
relationships between the two dependability algebras for the analysis of
shuffle-exchange networks~\cite{elderhalli2024dynamic}.

The present work has a different emphasis. Rather than verifying a particular
qualitative, probabilistic, or dynamic analysis procedure, we develop an
executable semantic foundation and reusable metatheory for a general Boolean
fault-tree language. AND, OR, NOT, NAND, and NOR are represented within a
single inductive syntax, while the positive fragment is identified internally
by the predicate \texttt{Positive}. The same configuration-based semantics
supports both concrete evaluation and formal reasoning, and the resulting
metatheory includes Boolean algebraic properties, semantic equivalence, and
the generic theorem
$\texttt{Positive}\;t \Rightarrow \texttt{Monotone}\;t$.

The semantic-equivalence result also differs from earlier DFT transformation
work. The verified rewriting rules of~\cite{elderhalli2019rewriting} establish
the correctness of specific transformations over dynamic fault-tree
expressions, whereas the equivalence relation developed here identifies two
\texttt{GFTree} terms whenever they evaluate identically under every
failed-event configuration. Similarly, the DFT--DRBD equivalence established
in~\cite{elderhalli2024dynamic} relates two different dependability algebras,
whereas our relation is internal to a single executable fault-tree semantics.


\section{Conclusion and Future Work}
\label{sec:conclusion}

This paper presented a reusable semantic framework for general fault trees in
Lean~4. The framework combines a unified syntax for monotone and non-monotone
operators with executable Boolean semantics, explicit well-formedness
conditions, and a predicate-based characterization of the positive fragment.
Building on these foundations, we developed a machine-checked metatheory
covering structural properties, Boolean algebraic laws, semantic equivalence,
and monotonicity. In particular, we proved the generic result that every
positive fault tree is semantically monotone, providing reusable semantic
infrastructure for subsequent verified fault-tree analyses.

The applicability of the framework was demonstrated through a satellite solar-array deployment comprising a hinge subsystem and the complete mechanical deployment model. Both models were represented and
evaluated using the same language and executable semantics. After establishing their well-formedness and positivity, monotonicity follows directly from the
generic {\small{\texttt{positive}}} {\small{\texttt{\_monotone}}} theorem. The case study therefore demonstrates how model-specific verification obligations can be combined with reusable language-level results when formalizing engineering fault trees.

Future work will build verified analysis procedures on top of this semantic
foundation. For appropriate fragments of the general language, this includes
cut-set and minimal-cut-set generation with correctness proved against the
executable semantics. We also plan to investigate probabilistic semantics for
quantitative reliability analysis, extensions with dynamic fault-tree
operators, verified semantics-preserving transformations and simplification,
and increased proof automation. These developments will retain the central
design principle of the present work, separating reusable semantic foundations
from the analysis procedures verified over them.


\bibliographystyle{splncs04}
\bibliography{Biblio}




\appendix

\section{Solar-Array Fault-Tree Event Mapping}
\label{app:solar-mapping}


The complete mechanical-system model follows the event hierarchy of the satellite solar-array fault tree in~\cite{SolarArray2011}. Table~\ref{tab:solar-events} gives the correspondence between the hierarchical markers and the $33$ basic failure events represented in the Lean~4 formalization. As discussed in Section~\ref{sec:casestudy}, the reconstruction of marker $T_8$ additionally preserves the $M_7$ and $M_8$ branches shown beneath it in the fault-tree diagram in~\cite{SolarArray2011}.

\begin{table*}[!ht]
\centering
\caption{Mapping of solar-array fault-tree markers to basic failure
events~\cite{SolarArray2011}.}
\label{tab:solar-events}
\renewcommand{\arraystretch}{1.08}
\small
\begin{tabular}{ccl}
\toprule
\textbf{Published Marker} &
\textbf{Basic Event} &
\textbf{Failure Description} \\
\midrule

$S_1$    & $G_1$    & Battery energy exhaustion \\
$S_2$    & $G_2$    & Photosensor failure \\
$S_3$    & $G_3$    & Control-system failure \\
$S_5$    & $G_4$    & Electronic arcing \\
$S_6$    & $G_5$    & Cutter failure \\
$S_7$    & $G_6$    & Human misoperation \\
$S_8$    & $G_7$    & Deadlocking in the trip mechanism \\
$S_{13}$ & $G_8$    & Space-particle impact \\
$S_{14}$ & $G_9$    & Hinge-clearance vibration \\
$S_{15}$ & $G_{10}$ & Thermal deformation of the solar panel \\

$T_1$    & $G_{11}$ & Disordered pulse signal \\
$T_2$    & $G_{12}$ & Mechanical failure of the motor \\
$T_3$    & $G_{13}$ & Electronic failure of the motor \\
$T_6$    & $G_{14}$ & Insufficient preload of the torsion spring \\
$T_8$    & $G_{15}$ & High friction coefficient \\
$T_9$    & $G_{16}$ & Fracture of the closed cable loop (CCL) \\
$T_{10}$ & $G_{17}$ & Locking hole out of shape \\
$T_{11}$ & $G_{18}$ & Caging-pin deformation \\
$T_{14}$ & $G_{19}$ & Baffle deformation \\
$T_{15}$ & $G_{20}$ & Baffle fracture \\

$M_1$    & $G_{21}$ & Harmonic-reducer failure \\
$M_2$    & $G_{22}$ & Gear failure \\
$M_3$    & $G_{23}$ & Hinge deadlock \\
$M_5$    & $G_{24}$ & Insufficient preload of the CCL \\
$M_6$    & $G_{25}$ & CCL deformation \\
$M_7$    & $G_{26}$ & Structural fault caused by space particles \\
$M_8$    & $G_{27}$ & Lubricant failure \\
$M_9$    & $G_{28}$ & Caging-pin fracture \\
$M_{10}$ & $G_{29}$ & Caging-pin deformation \\
$M_{11}$ & $G_{30}$ & Insufficient spring torque \\
$M_{12}$ & $G_{31}$ & Spring fracture \\

$FI_1$   & $G_{32}$ & Cable slip \\
$FI_2$   & $G_{33}$ & Wheel deadlock \\

\bottomrule
\end{tabular}
\end{table*}


\end{document}